\documentclass[11pt,a4paper]{article}

\usepackage[margin=2.5cm]{geometry}
\usepackage[utf8]{inputenc}
\usepackage[T1]{fontenc}
\usepackage{lmodern}
\usepackage{microtype}
\usepackage{amsmath,amssymb}
\usepackage{graphicx}
\usepackage{booktabs}
\usepackage{tabularx}
\usepackage{array}
\usepackage{caption}
\usepackage[round,authoryear]{natbib}
\usepackage{xcolor}
\usepackage{xurl}
\usepackage[colorlinks=true, linkcolor=blue!55!black, citecolor=blue!55!black, urlcolor=blue!55!black]{hyperref}

\title{\textbf{Dependency-based framework for assessing the partitionability of dynamic agent-based economic models}}

\author{
  Claudia Graf$^{1}$ and Patrik Christen$^{1,2,*}$\\[6pt]
  \small $^{1}$Institute for Information Systems, FHNW, Olten, Switzerland\\
  \small $^{2}$Institute for New Economic Thinking at the Oxford Martin School,\\
  \small University of Oxford, Oxford, UK\\
  \small $^{*}$Corresponding author. E-mail: \href{mailto:patrik.christen@fhnw.ch}{patrik.christen@fhnw.ch}
}

\date{}

\begin{document}

\maketitle

\begin{abstract}
This study examines how dynamic and stochastic interaction structures affect the partitionability of agent-based economic models and which recurring interaction patterns appear suitable for partitioning under different structural conditions. First, a dependency-based partitionability assessment framework is developed by combining perspectives from agent-based economic modelling, network theory, graph partitioning, and parallel and distributed simulation. The framework evaluates dependency alignment, communication and synchronisation, and stability and adaptation, while treating workload balance as a cross-cutting constraint. Second, the framework is applied to a controlled goods-market dependency prototype and to the INET Oxford macromodel. In the controlled goods-market prototype, cross-partition transactions jump from roughly 1\% to 34\% under a regional supply disruption, reversing the best-aligned scheme from country-based to industry-based across all 20 simulation seeds, while 12.2--78.5\% of supplier relations change at every timestep across the four non-intervention scenarios; in the INET Oxford macromodel, 86.2\% of represented firm input-purchase quantity remains within country partitions across five seeds and 120 timesteps. The applications demonstrate how the framework can be used to compare candidate partitioning schemes and assess whether dependency alignment under these schemes remains stable or whether persistent deterioration creates a reason for reassessment. They also show that it is possible to create effective partitions based on economic structures.
\end{abstract}


% =========================================================================
% INTRODUCTION
% =========================================================================
\section{Introduction}

Agent-based computational economics approaches economic systems from the bottom up by explicitly modelling autonomous agents and the interactions between them \citep{Tesfatsion2002}. Agent-based models more generally represent agents, behavioural rules, and interactions and can account for differences in agent attributes, states, and behaviour \citep{Macal2010}. These features make agent-based modelling suitable for analysing systems in which aggregate patterns arise from the behaviour and interaction of individual entities \citep{Bonabeau2002}. \citet{Tesfatsion2005} presents the economy as an evolving system in which interactions among individual actors contribute to aggregate patterns that subsequently shape later behaviour. Interactions are not only individual events within an agent-based economic model; their pattern and organisation help determine how agent-level behaviour contributes to wider economic outcomes.

As agent-based models become larger or more empirically detailed, the computational effort required to execute them can become increasingly relevant. \citet{Axtell2025} note that advances in computing hardware and data availability have made larger and more empirically grounded agent-based models more feasible. At the same time, behavioural rules and interaction mechanisms are applied across successive simulated periods \citep{Macal2010}. Stochastic models may also need to be executed repeatedly at different stages of model development and analysis, including parameter fitting, model checking, robustness assessment, and experimentation \citep{An2021}. Computational demands may therefore arise from the size and detail of a model, from repeated interaction processes within a simulation run, and from the number of repeated runs required for model analysis.

Parallel and distributed simulation provide one way of addressing such computational demands through concurrent execution, meaning that more than one part of a computation is processed at the same time \citep{Fujimoto2001}. However, model components executed concurrently may still need to exchange information and coordinate their execution when they remain interdependent \citep{Fujimoto2001}. \citet{Axtell2025} explain that almost all agent-based models execute sequentially because implementing concurrent execution for individual agents is technically difficult. \citet{Axtell2016}'s full-scale model of the United States private sector provides a concrete economic example of the importance of the selected computing architecture. He reports that distributing one model instance across several machines was ineffective because dense agent interactions created excessive communication between processes, while a single multicore workstation performed best among the architectures examined \citep{Axtell2016}. More broadly, this highlights a persistent alignment tension between dynamically rewiring interaction networks and the static partition or memory schemas imposed by conventional parallel programming and hardware \citep{Christen2027WCCS}.

For the present study, this example illustrates that large model scale and high computational demand do not by themselves make distributed execution across multiple machines beneficial. The usefulness of dividing a model into parts for concurrent execution also depends on how its components depend on one another and how much information exchange and coordination the division would require. This raises the question of whether application-specific economic structures, such as countries, industries, markets, or recurring trading relations, correspond to concentrations of realised dependencies that could provide useful bases for partitioning and whether these concentrations remain stable during execution. This study addresses that question by developing a dependency-based assessment framework and applying it to controlled goods-market dependencies and dependencies realised in the INET Oxford macromodel developed by the Complexity Economics Group at the Institute for New Economic Thinking (INET) at the Oxford Martin School, University of Oxford \citep{Wiese2024,INETComplexity2026}.

The difficulty of decomposing an agent-based economic model is shaped by how interactions connect its components and create dependencies. In this study, a dependency is a relation through which the processing or state of one model component relies on information, events, or state changes associated with another component. \citet{Newman2010} explains that a system's behaviour can be affected by the pattern of connections between its components, while \citet{Bargigli2014} describe multiple forms of interaction structure in agent-based economics. From a partitionability perspective, the relevant question is therefore how these interaction-induced dependencies are organised within the model. Dependencies may remain concentrated within relatively cohesive parts of a model, or they may connect otherwise distinct parts through highly connected components, markets, or shared coordination mechanisms. This shifts the analytical focus from agents as isolated computational units to the dependency structure created through their interactions.

In this study, partitionability refers to the degree to which a configured agent-based economic model can be divided into comparatively independent or weakly coupled subsystems for the parallel or distributed execution of a single simulation run. Here, weak coupling means limited reliance on components assigned elsewhere. A partition is a logical group of model components intended for concurrent execution, while a candidate partitioning scheme specifies how components are assigned to such groups. Dependency alignment describes how realised dependencies are distributed within and across the boundaries created by a partitioning scheme. Communication is the transfer of information between partitions, whereas synchronisation coordinates when their execution can proceed.

To assess partitionability under dynamic and stochastic conditions, the study examines the organisation and temporal development of realised dependencies over time and across repeated simulation runs. A favourable decomposition limits communication and synchronisation between partitions, avoids substantial workload imbalance---meaning that computational work is not concentrated disproportionately in individual partitions---and does not require frequent repartitioning. Repartitioning means changing the assignment of model components after execution has begun. This working definition combines distributed-simulation and graph-partitioning perspectives. A distributed simulation can be organised into logical processes, each of which maintains part of the model state, processes assigned timestamped events, and must preserve correct temporal ordering \citep{Fujimoto2001}. Graph partitioning instead focuses on dividing a graph into balanced parts while reducing the number or weight of edges that cross between partitions \citep{Karypis1998,Buluc2015}. When the underlying graph changes, repartitioning may additionally need to consider balance, communication costs, and migration costs \citep{Buluc2015,Avin2020}. Taken together, these perspectives connect favourable decomposition to both the distribution of computational work and the coordination requirements created by the dependency structure. The organisation and stability of these dependencies are central to the present problem.
Dynamic interaction structures complicate this stability because dependencies can be reconfigured as agent states and network relations develop together \citep{Gross2008}. In an agent-based economic model, agents may change state, adapt, or alter their interaction partners, thereby reconfiguring dependencies between model components. A decomposition that appears weakly coupled at one point may consequently become more strongly coupled when new dependencies cross previously useful partition boundaries. \citet{DAngelo2017} notes that interaction partners may change during execution, potentially requiring entities to be reassigned to different computational components. The relevant challenge is therefore not simply that individual relations can change, but whether persistent structural change weakens dependency alignment under the current partitioning scheme or creates a need to revise the scheme.
Stochastic interaction mechanisms introduce a related form of variability because probabilistically realised encounters and partner selection can generate different dependency structures \citep{Kirman1993,Bargigli2014}. In such settings, dependencies may arise through realised encounters rather than being fully determined by persistent relational structures. Because agent-based simulations with stochastic elements can produce different realisations across repeated runs \citep{Axtell2025}, the resulting dependency structures may vary both during a simulation and between runs of the same model. Stochastic variation does not necessarily prevent partitioning, but it may complicate the identification of recurring dependency structures when the overall pattern of dependencies differs substantially across simulation runs.
These structural conditions become computationally relevant when dependencies cross boundaries between concurrently executing components because information exchange and coordination are then required \citep{Fujimoto2001}. \citet{Xu2017} note that synchronisation overhead depends on communication volume and the number of messages exchanged between logical processes. The runtime consequences of cross-partition dependencies therefore depend on the implementation. \citet{DAngelo2017} emphasises that remote communication is substantially more costly than local communication in distributed simulation, while \citet{Glake2022} note that unsuitable partitioning schemes in distributed multi-agent simulations can increase coordination requirements and create substantial performance risks. The central problem is therefore whether dynamic and stochastic interaction structures in agent-based economic models permit the partitions created by candidate partitioning schemes to remain sufficiently weakly coupled to support parallel or distributed execution.
Based on the problem outlined above, the present study explores how dynamic and stochastic interaction structures affect the partitionability of agent-based economic models and determines which recurring interaction patterns appear suitable for partitioning, and under which structural conditions.
% =========================================================================
% RESULTS
% =========================================================================
\section{Results}
\subsection{Interaction patterns}
Interaction patterns are the basis for the developed framework to assess partitionability. The first result of the present study is a description of the relevant interaction patterns and how they relate to partitionability.
Locality provides a comparatively favourable starting point when direct dependencies remain concentrated within neighbourhoods or regions that form the basis of a candidate partitioning scheme. \citet{Schelling1971} illustrates interaction based on local neighbourhood conditions, while \citet{Watts1998} show that predominantly local structures may also contain long-range connections. From a partitionability perspective, locality is useful when most relevant dependencies remain internal under a neighbourhood- or region-based partitioning scheme and the exceptions remain limited. Long-range relations, mobility, or shared mechanisms can weaken this alignment when they repeatedly connect components across the selected partition boundaries. Locality must also be considered in relation to workload because computational activity may be unevenly concentrated across regions. Its structural advantage therefore depends on whether local dependency concentration remains stable and computational work can also be distributed across the resulting partitions.
Community-based structures can support candidate partitioning schemes when the partition boundaries preserve the groups in which dependencies are concentrated \citep{Fortunato2010,Girvan2001}. Under such a scheme, a larger proportion of dependencies may remain internal. The strength of this advantage depends, however, on the extent and distribution of external relations. External relations may be concentrated around particular boundary components \citep{Fortunato2010}, while the relationship between external and total connectivity can vary across community structures \citep{Lancichinetti2010}. Nested communities further mean that more than one grouping may provide a plausible basis for a partitioning scheme \citep{Fortunato2010}. A community-based structure therefore supports partitionability most clearly when the selected level provides cohesive and sufficiently separated groups, the group structure remains stable, and computational work is not concentrated disproportionately within a small number of groups.
Hub-based patterns create more mixed conditions because connectivity is concentrated around particular components. Network structures with strongly heterogeneous connectivity illustrate the concentration of many relations around highly connected nodes \citep{Barabasi1999,Albert2001}. From a partitionability perspective, such nodes can connect parts of a model that would otherwise remain more separated. Relative to a candidate partitioning scheme, the main question is where the highly connected component and its dependencies are placed. Assigning a hub together with closely related components may keep some dependencies internal, but it may also concentrate workload if the hub and its interactions require substantial processing. If the hub is assigned separately or its dependencies span many partitions, coordination may be required across a larger number of partitions. Hub-based structures are therefore neither uniformly favourable nor unfavourable. Their partitionability implications depend on whether the dependencies of highly connected components remain concentrated within or between a limited set of partitions, whether their structural roles remain stable, and how computational work is distributed around them.
Random matching depends particularly strongly on the constraints of the matching process. \citet{Kirman1993} illustrates probabilistic encounters that are not based on specified proximity, while \citet{Bargigli2014} describe partner selection as potentially governed by probabilistic rules. When matching remains constrained within groups, regions, or other domains, individual partners may change while aggregate dependency concentration continues to align with a candidate partitioning scheme. In contrast, frequent and widely distributed encounters can repeatedly create dependencies across partition boundaries and weaken dependency alignment over time and across simulation realisations. Random matching does not by itself imply workload imbalance, although changes in interaction activity may alter the amount of work associated with particular model components. The pattern therefore provides weaker structural support for a static partitioning scheme when matching is frequent, widely distributed, and weakly constrained by recurring domains. It may still support a static scheme when the matching process preserves aggregate dependency concentration.
\subsection{Framework for partitionability assessment}
\begin{figure}[htbp]
\centering
\includegraphics[width=0.88\textwidth]{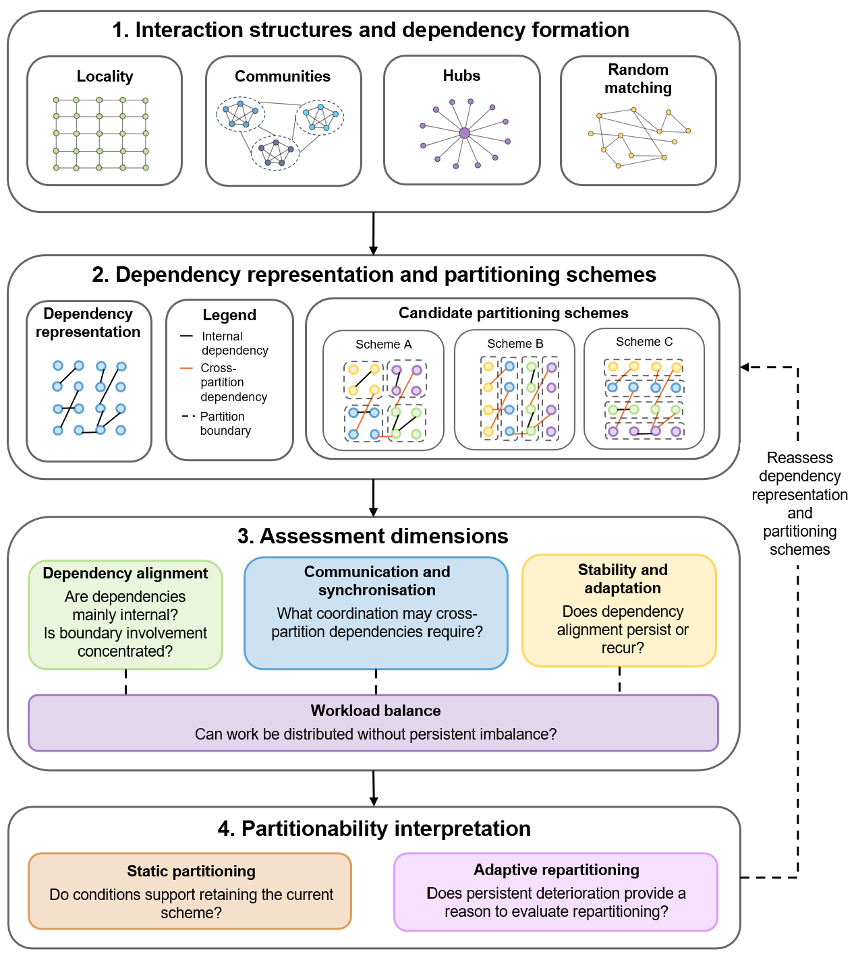}
\caption{Overview of the proposed partitionability assessment framework for agent-based economic modelling.}
\label{fig:framework}
\end{figure}

The second result is the framework for partitionability assessment, that is, a way to analyse the partitionability of agent-based economic models based on interaction patterns.
The framework assesses candidate partitioning schemes across three related dimensions: dependency alignment, communication and synchronisation, and stability and adaptation. Workload balance is treated as a cross-cutting constraint because favourable dependency conditions do not provide a useful computational decomposition when the resulting workload cannot be distributed without substantial imbalance. The framework is applied relative to a defined dependency representation and one or more candidate partitioning schemes. The dependency representation specifies which model components are treated as nodes and which relations are represented as dependencies, while a candidate partitioning scheme assigns these components to computational partitions. This allows the dependency structure to be examined relative to the resulting partition boundaries. The three assessment dimensions do not provide a universal numerical threshold for partitionability. Instead, they identify the dependency and workload conditions that should be inspected and compared before static partitioning is retained or adaptive repartitioning is considered.
Figure~\ref{fig:framework} summarises how the dependency-based assessment framework is applied. Interaction processes and recurring interaction patterns form the context in which dependencies arise and develop. A dependency representation specifies the model components, relations, attributes, and aggregation level to be assessed, while candidate partitioning schemes assign the represented components to computational partitions. The resulting internal and cross-partition dependencies are examined through dependency alignment, communication and synchronisation, and stability and adaptation, with workload balance treated as a cross-cutting constraint. The assessment indicates whether the observed conditions provide a comparatively stable basis for retaining the current partitioning scheme or whether persistent deterioration makes reassessment and possible repartitioning relevant. Weak alignment under one candidate partitioning scheme does not automatically justify adaptive repartitioning. The dependency representation and candidate partitioning schemes may first need to be reconsidered, and any adaptive response must ultimately be assessed against its monitoring, migration, and repartitioning costs. Schemes A, B, and C in Figure~\ref{fig:framework} illustrate alternative ways of assigning the same represented model components to partitions; they do not represent specific partitioning algorithms.
\subsection{Partitionability assessment of controlled goods-market prototype}
\begin{figure}[htbp]
\centering
\includegraphics[width=0.78\textwidth]{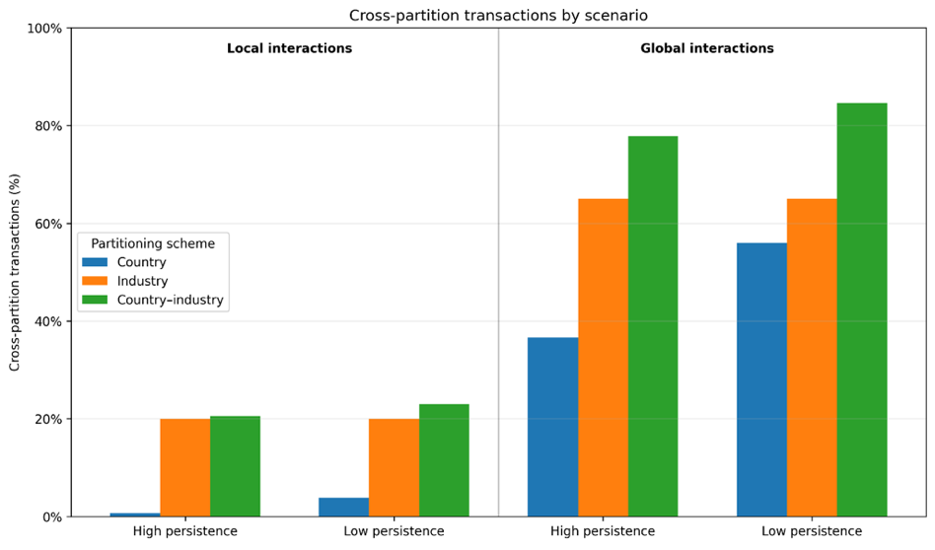}
\caption{Cross-partition transactions by scenario. Each bar shows the normalised cross-partition transaction percentage, calculated by averaging the per-timestep percentage over timesteps 0--999 within each seed and then averaging the 20 seed-level means. The y-axis ranges from 0\% to 100\%.}
\label{fig:prototype_scenarios}
\end{figure}

\begin{figure}[htbp]
\centering
\includegraphics[width=0.78\textwidth]{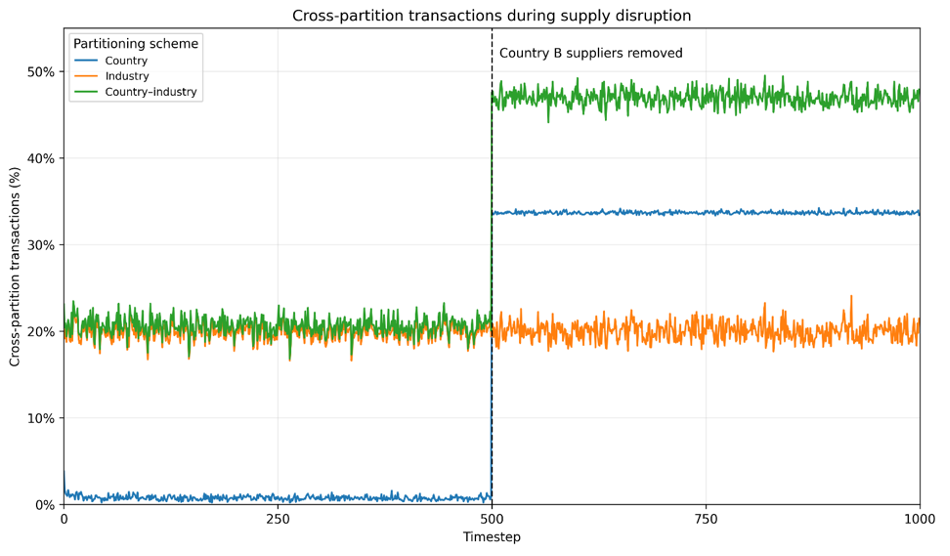}
\caption{Cross-partition transactions during the regional supply disruption. Each point shows the normalised cross-partition transaction percentage at the corresponding timestep, averaged across 20 simulation seeds. The y-axis is limited to 0--55\% to make variation within the observed range easier to distinguish.}
\label{fig:prototype_disruption}
\end{figure}

The framework is operationalised through observable indicators and examined in two complementary applications. A controlled goods-market dependency prototype uses a $2 \times 2$ design combining local and global interaction conditions with high and low supplier persistence. Global interaction opportunities activate a larger proportion of possible dependency edges and increase the percentage of cross-partition transactions. Lower supplier persistence leads to more frequent supplier changes, but its effect on dependency alignment depends on the suppliers available for rematching: it remains limited when alternatives are predominantly local but becomes stronger when foreign alternatives are widely available. A paired regional supply-disruption intervention additionally reorganises geographical supplier availability while leaving the industry-demand mechanism unchanged. The best-aligned partitioning scheme changes from the country-based scheme to the industry-based scheme in all 20 simulation seeds, and the resulting ranking of partitioning schemes remains stable across later observation windows. Figure~\ref{fig:prototype_scenarios} compares the average percentage of cross-partition transactions across the four scenarios.
The regional supply disruption tests whether dependency alignment changes when the geographical condition supporting the favourable result under the country-based scheme is removed, as illustrated in Figure~\ref{fig:prototype_disruption}.
Taken together, the results show that local and global interaction conditions and supplier persistence have related but distinct implications for partitioning. Global interaction opportunities increase the percentage of active dependency edges and the percentage of cross-partition transactions, while lower supplier persistence leads to more frequent supplier changes. These changes do not necessarily require a different partitioning scheme because their effect depends on the suppliers available for rematching. The intervention provides a contrasting case in which persistent geographical reorganisation changes the ranking of partitioning schemes and creates a reason to reassess the initially favourable scheme.
Individual supplier relations turn over substantially at every timestep (Table~\ref{tab:turnover}). Even under high supplier persistence, 12.2\% (local) and 16.9\% (global) of realised transactions involve a supplier that differs from the buyer's previous supplier for the demanded industry; under low persistence, this share rises to 66.1\% and 78.5\%. At the group level, between 24.6\% and 37.8\% of active dependency edges were not active in the preceding timestep. The regional supply disruption reorganises dependencies in a different way: supplier-relation turnover remains at 12.4\% both before and after timestep 500, yet the domestic transaction share falls from 99.3\% to 66.3\% and the number of active group-level edges rises from 19.7 to 23.0. One third of trade is therefore re-routed in a single step without any increase in ordinary supplier churn.
\begin{table}[htbp]
\centering
\small
\renewcommand{\arraystretch}{1.2}
\begin{tabularx}{\textwidth}{>{\raggedright\arraybackslash}X >{\centering\arraybackslash}p{2.4cm} >{\centering\arraybackslash}p{2.2cm} >{\centering\arraybackslash}p{2.4cm} >{\centering\arraybackslash}p{2.6cm}}
\toprule
\textbf{Scenario} & \textbf{Previous-supplier retention (\%)} & \textbf{Previous-supplier eligibility (\%)} & \textbf{Supplier-relation turnover (\%)} & \textbf{Edges retained from the previous timestep (\%)} \\
\midrule
Local, high persistence  & 88.6 & 99.0 & 12.2 & 75.4 \\
Global, high persistence & 86.4 & 96.0 & 16.9 & 69.1 \\
Local, low persistence   & 35.2 & 96.2 & 66.1 & 68.9 \\
Global, low persistence  & 22.8 & 94.1 & 78.5 & 62.2 \\
\bottomrule
\end{tabularx}
\caption{Temporal turnover of supplier relations in the controlled prototype. Per-timestep values are averaged over timesteps 0--999 within each seed and then across the 20 seed-level means; seed-level standard deviations are at most 0.3 percentage points.}
\label{tab:turnover}
\end{table}
\subsection{Partitionability assessment of INET Oxford macromodel}
\begin{figure}[htbp]
\centering
\includegraphics[width=0.78\textwidth]{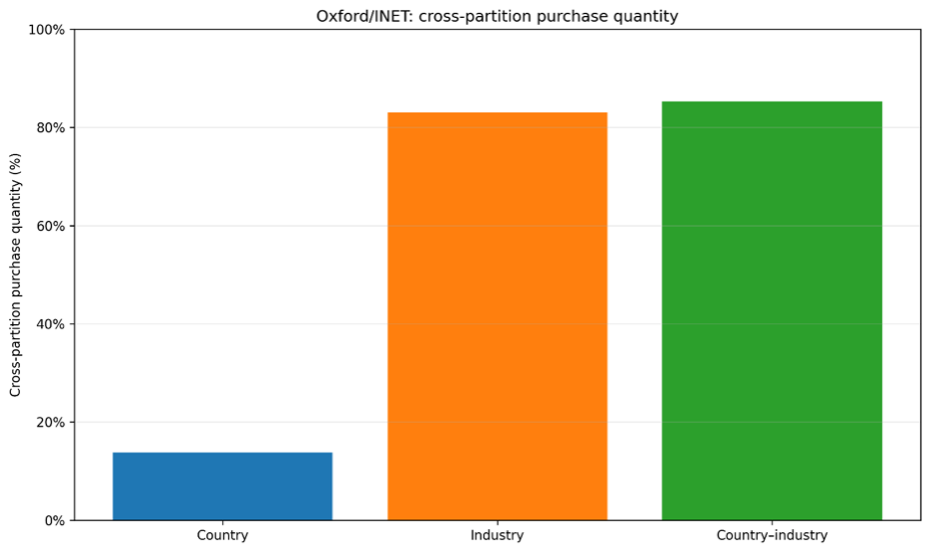}
\caption{INET Oxford macromodel cross-partition purchase quantity by partitioning scheme. Each bar shows the normalised per-timestep cross-partition purchase-quantity percentage, averaged over 120 timesteps within each seed and then across the five seed-level means. The y-axis ranges from 0\% to 100\%.}
\label{fig:inet_results}
\end{figure}

A direct application extracts realised firm input-purchase dependencies weighted by purchase quantity from the INET Oxford macromodel. An average of 86.2\% of represented purchase quantity remains within country partitions, whereas more than 83\% crosses partition boundaries under both industry-based partitioning schemes. This ranking remains stable across five simulation seeds and six observation horizons. However, 75.6\% of the represented region-industry groups have at least 10\% of their incident purchase quantity crossing partition boundaries under the country-based scheme, showing that the country groups are not isolated. Figure~\ref{fig:inet_results} shows a pronounced difference between the country-based partitioning scheme and the two industry-based partitioning schemes.
Taken together, the two applications show how the framework can be used to compare candidate partitioning schemes under deliberately controlled conditions and under dependencies generated by an independently developed model. The direct application identifies a stable ranking of partitioning schemes for one realised dependency channel in the INET Oxford macromodel. These findings support the framework's use for the structural comparison of candidate partitioning schemes.
% =========================================================================
% DISCUSSION
% =========================================================================
\section{Discussion}
The analysis connects the interaction processes through which an agent-based model evolves with the problem of assigning model components to partitions for concurrent execution. Network concepts provide a way to represent dependencies between model components, graph-partitioning concepts describe how candidate partitioning schemes assign these components and thereby classify dependencies as internal or cross-partition, and distributed-simulation concepts explain why cross-partition dependencies may create communication and coordination requirements. This combination centres the assessment on the dependency conditions associated with candidate partitioning schemes. The same model may produce different dependency conditions depending on its mechanisms and execution state. Countries, industries, markets, regions, and other model categories should therefore be treated as possible bases for candidate partitioning schemes whose dependency alignment must be assessed, rather than as inherently weakly coupled computational subsystems.
The framework organises the assessment through dependency alignment, communication and synchronisation, and stability and adaptation, with workload balance treated as a cross-cutting constraint. It does not classify models as partitionable or non-partitionable, establish universal thresholds, or identify one universally favourable partitioning scheme. Its contribution is to make explicit the structural, coordination, temporal, and workload conditions that should be examined before static partitioning or adaptive repartitioning is selected. The conditional interpretation of locality, communities, hubs, and random matching forms part of this contribution. These patterns describe structural starting conditions rather than fixed partitionability categories. Their implications depend on whether realised dependencies remain concentrated within the partitions created by a candidate partitioning scheme, how cross-partition dependencies are distributed and coordinated, whether dependency alignment persists or recurs, and whether computational work can be distributed with acceptable balance.
Repository inspection, the controlled prototype, and the direct INET Oxford macromodel application provide complementary ways of applying the framework. Repository inspection identifies model-defined structures and processes that may provide units for the dependency representation or generate dependencies. The controlled prototype varies selected dependency-generating conditions deliberately, while the direct application observes dependencies produced by an independently developed economic model. Together, the applications show that countries, industries, and other model-defined groups can be tested as bases for candidate partitioning schemes rather than assumed to form suitable computational partitions. The number of partitions describes the granularity of a candidate partitioning scheme rather than its expected speed-up or a fixed assignment to processing units. Computational suitability would still depend on workload balance and cross-partition coordination.
The controlled prototype contributes by comparing local and global interaction conditions under high and low supplier persistence. Global interaction opportunities increase the percentage of active dependency edges and the percentage of cross-partition transactions under both supplier-persistence conditions. Lower supplier persistence leads to substantially more frequent supplier changes, but its effect on aggregate dependency alignment depends on the suppliers available for rematching. Under local interactions, frequent supplier replacement produces only limited deterioration in dependency alignment under the country-based scheme, whereas under global interactions it produces a considerably larger increase in cross-country dependencies. The unchanged results under the industry-based scheme within each interaction condition additionally show that frequent supplier changes need not alter dependency alignment when the organising industry-demand mechanism remains stable. Previous-supplier retention, group-level edge retention, and stability of dependency alignment therefore describe distinct forms of temporal consistency. Even under high persistence, more than one in ten supplier relations changes at every timestep, a rewiring rate that any memory layout for such models must absorb. The supply disruption shows, conversely, that structural reorganisation can occur without any increase in this ordinary turnover. Dynamic or stochastic variation in individual relations need not remove wider structural tendencies or create a reason to reassess a static partitioning scheme.
The paired supply disruption demonstrates a persistent structural change that reverses the ranking of the candidate partitioning schemes. Its exact pre-intervention match and simultaneous no-disruption comparison distinguish the intervention effect from ordinary simulation development, while the unchanged industry-demand process isolates the reorganisation of geographical supplier availability. Before the intervention, predominantly domestic sourcing strongly aligns the dependency structure with the country-based partitioning scheme. Once Country B supply becomes unavailable, forced cross-border substitution weakens dependency alignment under the country-based scheme while leaving dependency alignment under the industry-based scheme approximately unchanged. The resulting reversal occurs in every simulation seed and later observation window. It provides a controlled example of how persistent deterioration in dependency alignment can create a reason to reassess the current partitioning scheme, but it does not establish whether adaptive repartitioning would produce a net runtime benefit. Specifically, cross-partition transactions jump from roughly 1\% to 34\% across all 20 simulation seeds when Country B supply becomes unavailable. Such shock-induced rewiring forces the migration of mutable agent states across memory boundaries and the global re-indexing of dependency structures in conventional object-oriented or statically partitioned simulations. Our results therefore underline the importance of memory-aware, coordinate-free data representations---such as immutable event regions or relational hypergraphs---that accommodate abrupt structural reorganisation without costly state migration.
The observed firm input-purchase channel is substantially better aligned under the country-based partitioning scheme than under the industry-based schemes, and this ranking remains stable across simulation seeds and observation horizons. The similar results of the two industry-based partitioning schemes reflect extensive cross-industry input demand: both classify cross-industry purchases as cross-partition, while the country-industry partitioning scheme additionally separates same-industry purchases across countries. At the same time, the group-level indicators qualify the stronger aggregate result under the country-based scheme. An average of 75.6\% of the represented region-industry groups have at least 10\% of their incident purchase quantity crossing partition boundaries. The country-based scheme therefore retains most represented purchase quantity internally, but the country groups are not isolated. The result identifies the best-aligned model-defined partitioning scheme for one dependency channel without establishing that it is a generally preferable computational decomposition. Together, the applications provide an early-stage structural assessment that can identify both persistent dependency alignment and conditions under which that alignment changes.
Several agent-based simulation approaches use application-specific information to define the decomposition. \citet{Wang2012} examine grid-based partitioning for distributed crowd simulation, while \citet{Xu2017} partition a road network into spatial subregions and consider both workload balance and dependencies between partitions. \citet{Xu2017} additionally show that minimising edge cuts alone may not minimise synchronisation overhead because the number of neighbouring partitions and the synchronisation protocol affect message exchange. \citet{Glake2022} use interaction-frequency information in an adaptive workload-aware approach. Together, these examples show that spatial, network, interaction, and workload information can inform candidate partitioning schemes. \citet{Breitwieser2023} improve the performance of the BioDynaMo simulation engine through shared-memory parallelisation, neighbour-search optimisation, and improvements in how data are arranged and accessed in memory. Their approach illustrates how recurring structures and processes within an application domain, including spatial neighbourhood interactions and mechanical agent operations, can inform the computational organisation and optimisation of an agent-based simulation.
There are also limitations to this study. The recurring interaction patterns are analytical abstractions: locality, communities, hubs, and random matching highlight different structural tendencies, but real agent-based economic models may combine several of them. The pattern comparison therefore supports structured reasoning rather than exhaustive classification. The controlled prototype uses generic countries and industries, illustrative parameter values, simplified supplier selection, and aggregated country-industry dependency nodes. The direct INET Oxford macromodel application extends the repository inspection by observing realised firm input-purchase quantities across repeated model executions. Nevertheless, the application remains limited to one dependency channel and one reduced-sample configuration. Turnover of individual supplier relations is measured only in the controlled prototype: with one representative firm per industry and model country, the INET Oxford macromodel application observes group-level purchase quantities in which individual relation turnover is not represented. Results by country should therefore be understood as structural findings for the tested reduced-sample model configuration rather than as findings about the actual economies of France, Canada, and the United States. The absence of an implemented parallel execution architecture remains the central computational limitation. A lower percentage of cross-partition dependencies or dependency weight does not by itself demonstrate lower coordination overhead or shorter execution time.
Besides extending the work to more cases, future work should include runtime experiments. Direct runtime experiments are required to determine whether cross-partition dependency measures, group-level cross-partition indicators, temporal stability, and measured workload predict communication, synchronisation, and execution performance. Relevant runtime measurements include execution time, communication volume and frequency, synchronisation waiting, rollback behaviour where optimistic execution is used, memory consumption, and processor workload. These experiments should also verify behavioural equivalence, meaning that concurrent execution preserves the intended interactions, activation order, timing, and resulting behaviour of the model. Because \citet{Axtell2000} shows that interaction topology and activation regime can affect model outcomes, performance gains from parallel execution should be assessed together with behavioural equivalence.
In conclusion, the findings of this study show that a central structural challenge for internal parallelisation arises from how realised dependencies are organised relative to candidate partitioning schemes. In the examined goods-market settings, predominantly domestic sourcing supported dependency alignment under the country-based scheme, extensive cross-industry input demand weakened dependency alignment under the industry-based schemes, and the controlled disruption showed that forced cross-border substitution could reverse the ranking of partitioning schemes. More generally, partitionability depends on the dependency channel examined, the economic mechanisms organising realised interactions, the candidate partitioning scheme, and whether computational work can be distributed with acceptable balance. Application-specific economic organisation may produce internally concentrated, comparatively separated, and temporally stable dependency structures that provide promising starting points for decomposition. However, dependency alignment under a candidate partitioning scheme may change when economic behaviour or conditions reorganise those dependencies. Internal parallelisation of economic agent-based models is therefore neither automatically feasible nor inherently hopeless. It is a model-specific and measurable design problem. The framework developed in this study provides a structured basis for comparing candidate partitioning schemes, identifying conditions that provide a reason for reassessment, and determining which workload and runtime measurements are needed to evaluate whether a structurally promising scheme is computationally beneficial.
% =========================================================================
% METHODS
% =========================================================================
\section{Methods}
\subsection{Interaction patterns}
To compare recurring ways in which dependencies are organised, this study distinguishes four analytical patterns: locality, communities, hubs, and random matching. The analytical value of these patterns lies in the different perspectives they provide on the distribution and realisation of dependencies. The four patterns are based on a conceptual synthesis of the literature discussed in the following and are not intended as mutually exclusive or exhaustive categories.
\textbf{Locality:} Drawing on Schelling's neighbourhood-based model, locality is treated here as a concentration of direct interactions within a limited neighbourhood rather than across the full population \citep{Schelling1971}. Access to interaction partners can also depend on social or economic proximity \citep{Bargigli2014}. Locality therefore refers more generally to interaction that remains concentrated within a limited spatial, economic, social, or relational neighbourhood. From a network perspective, local interaction patterns can resemble lattice-like or neighbourhood-based structures in which many edges connect nodes that are close within the underlying spatial or relational setting. \citet{Watts1998} show that regular local networks can exhibit high clustering, meaning that the neighbours of a node are frequently connected to one another, while reaching more distant parts of the network may require paths through several intermediate nodes.
\textbf{Communities:} Community structure is present when relations are concentrated more heavily within a group than across its boundary \citep{Fortunato2010,Girvan2001}. In agent-based economic models, comparable patterns may occur when agents or model components interact more frequently within sectors, regions, firms, markets, or social groups than across these categories. Community structure may occur at different strengths and levels of organisation. \citet{Fortunato2010} shows that community organisation may be hierarchical and that some nodes occupy positions linking otherwise more internally concentrated groups. A model may therefore contain internally concentrated groups that remain connected to the overall dependency structure and may be nested at several levels.
\textbf{Hubs:} Hub-based patterns are characterised here by an uneven distribution of connections in which a comparatively small set of nodes occupies substantially more highly connected positions than the rest of the network \citep{Barabasi1999,Albert2001}.
\textbf{Random matching:} \citet{Kirman1993}'s random-encounter model provides an example of a search and matching process that does not depend on specified proximity between agents. \citet{Bargigli2014} similarly describe partner selection as potentially stochastic, for example when changes between interaction partners depend on probabilistic rules. Matching may remain constrained by neighbourhood definitions, partner-selection rules, probability distributions, regions, markets, or other matching domains \citep{Bargigli2014}. A random matching process may generate widely distributed relations or preserve stronger concentrations within particular parts of a model. Because probabilistic selection can realise different partners as simulation execution proceeds, the resulting structure may be better described through the distribution of realised matches than through a fixed set of persistent relations \citep{Bargigli2014,Kirman1993}. Random matching patterns are therefore characterised by probabilistically realised partner relations and by the degree to which these relations remain structurally constrained or become widely distributed across the model.
\subsection{Structural characteristics}
Comparing these patterns requires a common set of structural characteristics that can be applied across local, community-based, hub-based, and random matching structures. This section considers cohesion and separation, connectivity concentration, edge attributes, and temporal stability. Together, these characteristics describe whether dependencies are concentrated within identifiable parts of the structure, accumulate around particular components, differ in direction or weight, and persist or recur over time.
\textbf{Cohesion and separation:} In this study, cohesion and separation describe how dependencies are distributed within identifiable parts of a structure and across their boundaries. Community structure illustrates this relationship: cohesion is reflected in the stronger concentration of relations within a community, while separation is reflected in the comparatively limited number of relations connecting that community to the overall network \citep{Fortunato2010,Girvan2001}. A community can therefore remain structurally distinct without being completely isolated.
\textbf{Connectivity concentration:} Connectivity concentration describes how unevenly direct dependencies are distributed across individual components, independently of how the network is divided into groups. Concentrated connectivity may take different forms. \citet{Jackson2008} describes a hub-and-spoke structure in an international trade network in which countries with relatively few trading partners tend to connect to larger countries with broader trading networks.
\textbf{Edge attributes:} Graph representations can distinguish relations by direction or weight \citep{Newman2003,Newman2010}. These attributes add information about the characteristics of a relation beyond whether an edge exists.
\textbf{Temporal stability:} Temporal stability describes the extent to which structural characteristics of a dependency structure persist as a simulation evolves or recur across stochastic realisations. Dynamic interaction structures may change as node states and network topology influence one another over time \citep{Gross2008}, while stochastic models may generate different realisations across runs with different random-number initialisations \citep{Axtell2025}. A dependency structure observed at one point in time or in one simulation realisation may therefore provide only a partial description of the relations generated by the model.
\subsection{Assessment dimensions}
\textbf{Dependency alignment:} Model-defined categories can provide bases for candidate partitioning schemes, but their organisational meaning does not necessarily imply structural separation in the realised dependency structure. \citet{Glake2022}, for example, show that spatial organisation does not provide a sufficient partitioning basis for all distributed multi-agent simulations. Countries, industries, regions, markets, or other model units can therefore inform candidate partitioning schemes, but their structural relevance depends on whether realised dependencies are concentrated within the resulting partitions rather than across their boundaries.
\textbf{Communication and synchronisation:} A repeatedly realised cross-partition dependency may require coordination more frequently than an occasional dependency, while the interpretation of a high-weight dependency depends on the dependency representation used. Direction may distinguish asymmetric from reciprocal dependencies, but its computational implication depends on how the corresponding interaction or state dependency is implemented. Timing relevance becomes important when information or events from another logical process affect when dependent processing can proceed or whether previously processed events remain causally valid \citep{Fujimoto2001,Ferscha1994}. The distribution of cross-partition dependencies across partitions provides an additional consideration. \citet{Fujimoto2001} notes that the communication required for null-message coordination can increase as the number of possible inter-process destinations increases, while \citet{Xu2017} relate synchronisation overhead to communication volume and message count. These observations suggest that dependencies concentrated between a limited number of partitions create different coordination conditions from dependencies distributed across many partitions. Shared markets or coordination mechanisms may similarly create cross-partition dependencies involving more partitions when they connect several otherwise more separated parts of a model.
\textbf{Stability and adaptation:} This dimension examines whether the dependency conditions identified through the preceding dimensions remain sufficiently consistent during simulation execution and, where stochastic variation is relevant, across repeated realisations.
\subsection{Operationalisation and applications}
\begin{figure}[htbp]
\centering
\includegraphics[width=0.88\textwidth]{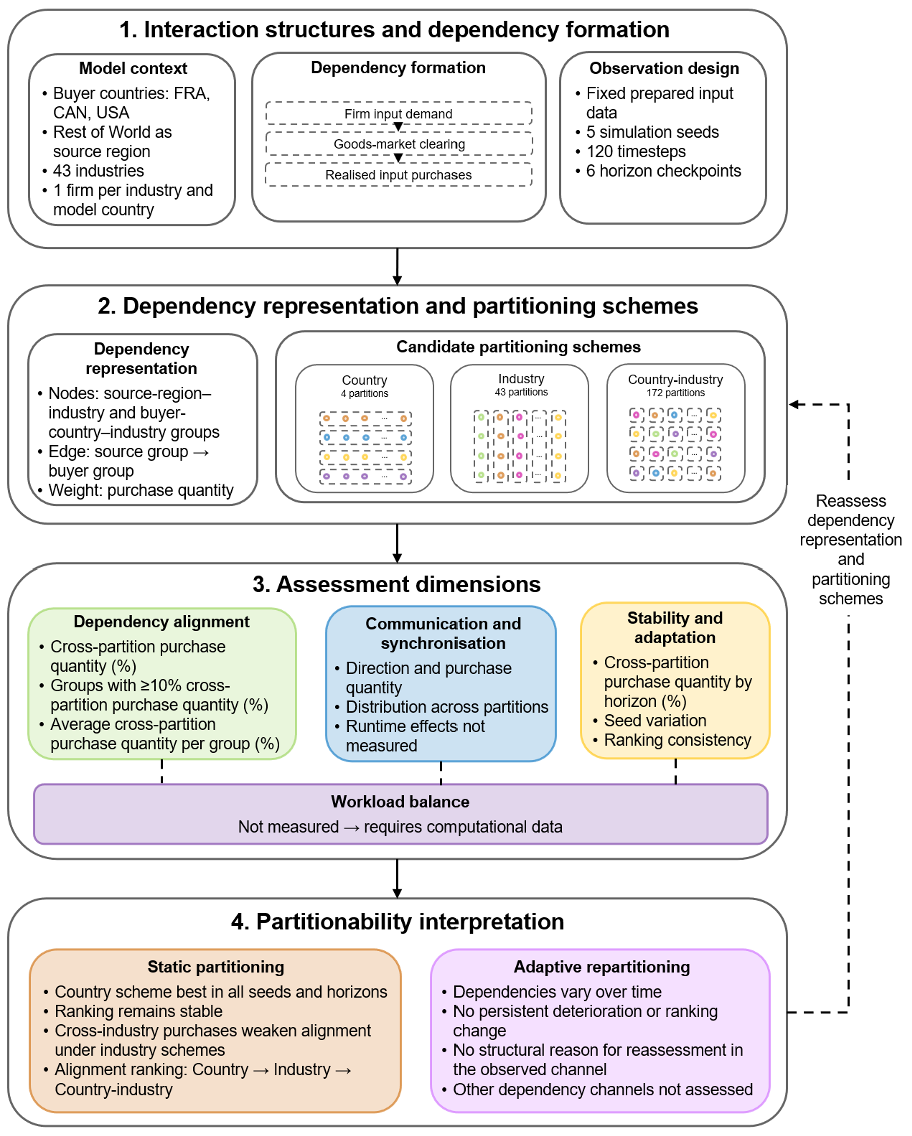}
\caption{INET Oxford macromodel goods-market operationalisation of the partitionability framework.}
\label{fig:inet_overview}
\end{figure}

\begin{figure}[htbp]
\centering
\includegraphics[width=0.88\textwidth]{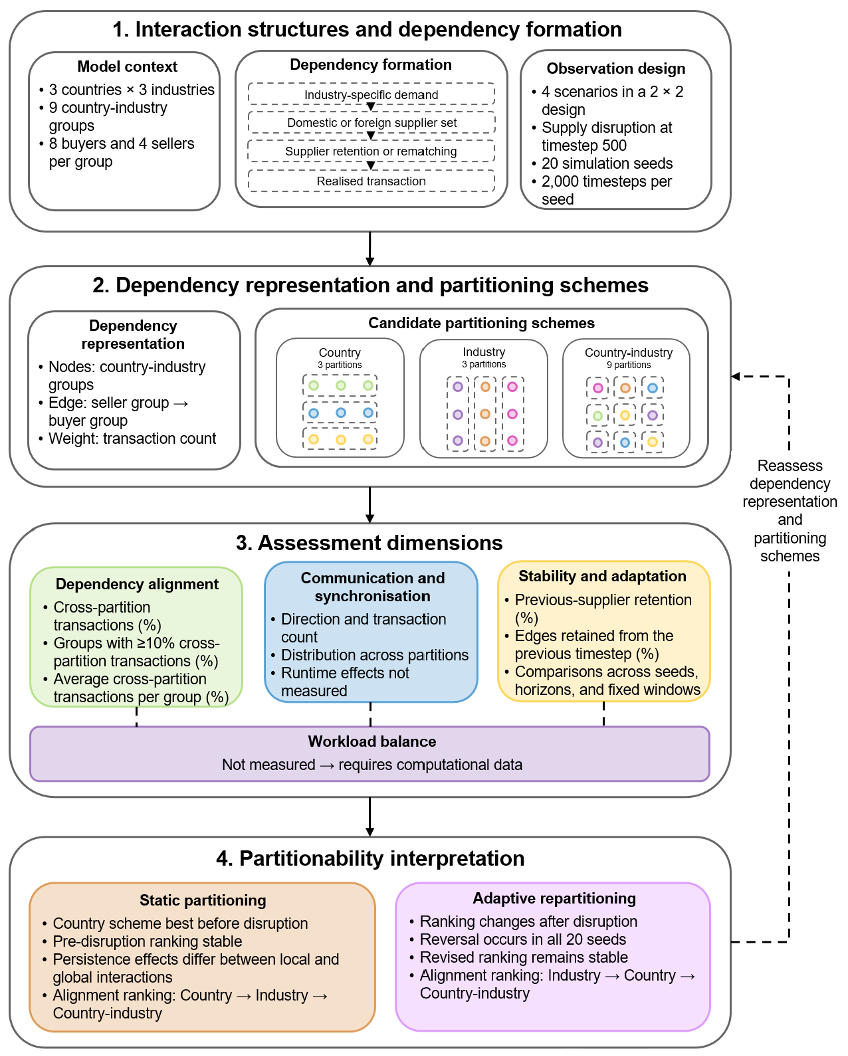}
\caption{Controlled prototype operationalisation of the partitionability framework.}
\label{fig:prototype_overview}
\end{figure}

\textbf{Operationalising the framework:} The first step is to define the model components and dependency relations relevant to the intended decomposition. Building on graph theory, relevant model components are represented as nodes and selected dependencies as edges. The node and edge definitions should correspond to the level at which partitioning is being considered. Candidate partitioning schemes are then applied to the resulting dependency graph. Model-defined categories such as countries, industries, regions, or markets may provide initial bases for these schemes, but their structural relevance depends on how realised dependencies intersect the resulting partition boundaries. A dependency is internal when the connected components are assigned to the same partition and cross-partition when they are assigned to different partitions. Comparing alternative partitioning schemes therefore shows how closely their boundaries align with the observed dependency structure.
No single indicator determines partitionability. The primary alignment measure is the percentage of represented dependency weight crossing partition boundaries. Where dependencies are unweighted, this corresponds to the percentage of represented dependencies crossing those boundaries. The step-to-step change in dependency alignment is the absolute difference between the current and preceding cross-partition percentages and indicates variation in overall dependency alignment, whereas edge retention measures indicate whether specific represented relations remain active between observations. Supplier-relation turnover measures the share of individual buyer--seller relations replaced at each timestep, independently of whether the replacement crosses a partition boundary. Measurements across different simulation horizons and stochastic realisations show whether dependency alignment remains similar over time and across repeated runs. All percentage indicators used in the applications are normalised proportions. Transaction-based indicators use realised transaction counts, purchase-quantity indicators use represented purchase quantity, and group-level indicators use the dependency weight incident to each group. Unless stated otherwise, per-timestep values are first averaged within each simulation seed, after which the seed-level means are averaged across seeds. Variation across seeds is measured using the sample standard deviation of the seed-level means. For the group-level indicators used in both applications, incident dependency weight refers to all represented dependency weight connected to a group, whether the group is the source or the buyer. In the controlled prototype, this weight is transaction count. In the direct INET Oxford macromodel application, it is the purchase quantity. Where a 10\% group-level threshold is used, it is a descriptive reporting choice rather than a universal threshold for partitionability.
\textbf{INET Oxford macromodel inspection:} The open-source INET Oxford \texttt{macro-main} repository \citep{INETComplexity2026} and its underlying modelling architecture \citep{Wiese2024} were inspected as a concrete agent-based macroeconomic modelling context in which the presented framework could be related to model-defined structures and dependency-generating mechanisms. The inspection addressed three questions: which model-defined components could provide bases for candidate partitioning schemes, which mechanisms could generate dependencies between these components, and which realised dependencies could be observed over simulated time? The simulation includes and coordinates country models, a Rest of World component, the goods market, exchange rates, simulation time, and associated processing steps. In the configured application, Rest of World aggregates countries that are not represented as explicit model countries and participates as an external-sector component rather than as a complete fourth country model. Each country model contains individuals, households, firms, banks, government and central-bank components, economy-level measures, and domestic markets.
The goods market was selected as the dependency-generating mechanism for direct observation because it connects firm input demand with domestic, foreign, and Rest of World supply \citep{Wiese2024,INETComplexity2026}. The goods market is not executed in isolation. The complete INET Oxford macromodel timestep is executed, and other markets and model components may affect the states and purchase plans entering the goods market. In this context, market clearing refers to allocating available supply to submitted demand and thereby determining the purchases that are actually realised. During market clearing, purchasing firms obtain intermediate and capital inputs from particular source regions and source industries, creating realised economic dependencies between model units. The observed quantities are then aggregated into directed dependencies from source-region--industry groups to buyer-country--industry groups. This procedure produces a weighted group-level dependency history that can be evaluated under country-based, industry-based, and country-industry partitioning schemes.
The edge weight represents realised purchase quantity observed at the source-region and industry level, and only firm input purchases in the goods market are covered. The analysis uses the original simulation architecture and model mechanisms within a configured three-country sample-data setup and does not cover all available countries, datasets, or model scales. The prepared data retain 43 detailed industries and use one representative firm per industry in each model country. This configuration preserves the industry dimension examined by the candidate partitioning schemes and corresponds to the region-industry level at which purchase dependencies are aggregated. For selected preprocessing inputs that are unavailable or unsupported for Canada and the United States, France is used as a proxy. Each simulation is observed for 120 timesteps.
Three candidate partitioning schemes are examined. The country-based partitioning scheme contains four source-region partitions: France, Canada, the United States, and Rest of World. A dependency remains internal when the source and buyer belong to the same model country. Rest of World sources form a separate partition and therefore create cross-partition dependencies when connected to buyers in one of the three model countries. The industry-based partitioning scheme contains 43 partitions and retains a dependency internally when the source industry and buyer industry are the same, irrespective of region. The country-industry partitioning scheme contains 172 region-industry partitions, corresponding to four source regions and 43 industries. A dependency remains internal only when both region and industry coincide. Buyers occur only in France, Canada, and the United States, while Rest of World occurs only on the source side. The country-industry partitioning scheme refines the industry-based scheme by subdividing each industry according to region. Every cross-industry dependency therefore crosses partition boundaries under both industry-based schemes, while same-industry purchases across countries cross boundaries only under the country-industry scheme. The main indicators are summarised in Table~\ref{tab:inet_indicators}, and a schematic overview of the model is depicted in Figure~\ref{fig:inet_overview}.
\begin{table}[htbp]
\centering
\small
\renewcommand{\arraystretch}{1.28}
\begin{tabularx}{\textwidth}{>{\raggedright\arraybackslash}p{4.3cm} >{\raggedright\arraybackslash}X >{\raggedright\arraybackslash}p{5.5cm}}
\toprule
\textbf{Indicator label} & \textbf{Meaning} & \textbf{Calculation} \\
\midrule
Cross-partition purchase quantity (\%) & Percentage of represented purchase quantity crossing partition boundaries & $\dfrac{\text{cross-partition purchase quantity}}{\text{total represented purchase quantity}} \times 100\%$ \\
\addlinespace
Groups with $\ge 10\%$ cross-partition purchase quantity (\%) & Percentage of represented region-industry groups in France, Canada, and the United States for which at least 10\% of incident purchase quantity crosses partition boundaries & $\dfrac{\text{groups meeting the 10\% threshold}}{129\text{ region-industry groups}} \times 100\%$ \\
\addlinespace
Average cross-partition purchase quantity per group (\%) & Average across the represented region-industry groups in France, Canada, and the United States of the percentage of incident purchase quantity crossing partition boundaries & Mean across 129 groups of \newline $\left(\dfrac{\text{cross-partition incident quantity}}{\text{all incident quantity}} \times 100\%\right)$ \\
\addlinespace
Complete-horizon cross-partition purchase quantity (\%) & Average per-timestep cross-partition purchase-quantity percentage over the complete 120-timestep horizon & Average the 120 per-timestep percentages within each seed, then average the five seed-level means \\
\addlinespace
Seed variation (percentage points) & Standard deviation of seed-level percentages & Sample standard deviation of the five seed-level percentages \\
\addlinespace
Cross-partition purchase quantity by horizon (\%) & Average per-timestep cross-partition purchase-quantity percentage from the beginning of the run up to each checkpoint & For each seed, average the per-timestep percentages from the beginning of the run up to the checkpoint, then average the five seed-level means \\
\addlinespace
Ranking consistency & Whether the ranking of the three partitioning schemes remains unchanged & Rank schemes from lowest to highest percentage, assign equal values the same rank, and compare the rankings across seeds and checkpoints \\
\bottomrule
\end{tabularx}
\caption{Main indicators and robustness summaries used in the direct INET Oxford macromodel assessment.}
\label{tab:inet_indicators}
\end{table}
\textbf{Controlled goods-market dependency prototype:} Four non-intervention scenarios form a controlled $2 \times 2$ design combining local and global interaction conditions with high and low supplier persistence. This separates changes in geographical and industrial interaction opportunities from changes in supplier persistence. A paired regional supply-disruption intervention additionally examines how persistent reorganisation of supplier availability affects dependency alignment under the candidate partitioning schemes.
The prototype represents three generic countries, labelled Country A, Country B, and Country C, and three generic industries, labelled Industry A, Industry B, and Industry C. Their combination creates nine country-industry groups. Each group contains eight buyers and four sellers, resulting in 72 buyers and 36 sellers per simulation run. Buyers and sellers have persistent heterogeneous characteristics drawn from bounded distributions, including buyer-specific preference and price-sensitivity factors and seller-specific price factors. All industries use the same baseline price so that relative prices within a demanded industry arise from seller-specific characteristics and temporary variation rather than arbitrary differences between the generic industries. At every timestep, each buyer generates one industry-specific demand. Own-industry demand occurs with a probability defined by the interaction condition, while either of the other two industries is selected with equal probability when another input is required. The demanded industry is selected before suppliers are considered, and the buyer then selects only among sellers capable of supplying that industry. Foreign-market access determines whether the candidate set contains sellers from all three countries or only domestic sellers. When a previous supplier for the demanded industry remains available, the supplier-persistence probability determines whether that relationship is retained. Otherwise, a seller is selected probabilistically using weights based on domestic preference and relative price, combined with a fixed uniform-choice component.
Domestic preference is the weight favouring domestic sellers in the seller-choice rule. Same-industry demand is the probability that a buyer demands an input from its own industry. Foreign-market access is the probability that foreign sellers are included in the candidate supplier set. Supplier-persistence probability is the probability of retaining an eligible previous supplier. A previous supplier is eligible when it supplies the currently demanded industry and remains in the candidate supplier set. Realised buyer-seller transactions are aggregated into directed dependencies between the nine country-industry groups. An edge extends from the seller's country-industry group to the buyer's country-industry group, and its weight is the number of transactions realised between the groups during the timestep. The local interaction condition combines strong domestic preference, high same-industry demand, and restricted foreign-market access, whereas the global interaction condition combines weaker domestic preference, lower same-industry demand, and high foreign-market access. Price importance and the uniform-choice weight are fixed at 0.25 in all four scenarios. The parameter values are dimensionless experimental settings selected to generate contrasting interaction conditions and are not empirical estimates (Table~\ref{tab:prototype_params}). The main indicators are summarised in Table~\ref{tab:prototype_indicators}, and Figure~\ref{fig:prototype_overview} depicts a schematic overview of the controlled prototype.
\begin{table}[htbp]
\centering
\small
\renewcommand{\arraystretch}{1.2}
\begin{tabularx}{\textwidth}{>{\raggedright\arraybackslash}X >{\centering\arraybackslash}p{2.3cm} >{\centering\arraybackslash}p{2.4cm} >{\centering\arraybackslash}p{2.3cm} >{\centering\arraybackslash}p{2.7cm}}
\toprule
\textbf{Scenario} & \textbf{Domestic preference} & \textbf{Same-industry demand} & \textbf{Foreign-market access} & \textbf{Supplier-persistence probability} \\
\midrule
Local, high persistence & 0.95 & 0.80 & 0.08 & 0.85 \\
Local, low persistence & 0.95 & 0.80 & 0.08 & 0.15 \\
Global, high persistence & 0.25 & 0.35 & 0.90 & 0.85 \\
Global, low persistence & 0.25 & 0.35 & 0.90 & 0.15 \\
\bottomrule
\end{tabularx}
\caption{Controlled prototype parameters in the $2 \times 2$ design.}
\label{tab:prototype_params}
\end{table}
All four scenarios retain stochastic temporary prices, demand choices, market-access decisions, retention decisions, and seller selection. For each seed, the scenarios use the same buyer and seller characteristics and separate reproducible random-number streams for these processes. The regional supply-disruption intervention is implemented as a paired version of the local, high-persistence scenario. From timestep 500 onward, all sellers in Country B become unavailable for the remainder of the simulation. Complete supplier unavailability is used because sellers are not subject to production-capacity constraints. The assessment combines cross-partition, group-level, scenario-check, and temporal indicators.
\begin{table}[htbp]
\centering
\small
\renewcommand{\arraystretch}{1.28}
\begin{tabularx}{\textwidth}{>{\raggedright\arraybackslash}p{4.3cm} >{\raggedright\arraybackslash}X >{\raggedright\arraybackslash}p{5.5cm}}
\toprule
\textbf{Indicator label} & \textbf{Meaning} & \textbf{Calculation} \\
\midrule
Cross-partition transactions (\%) & Percentage of realised transactions whose seller and buyer are assigned to different partitions & $\dfrac{\text{cross-partition transactions}}{\text{all realised transactions}} \times 100\%$ \\
\addlinespace
Groups with $\ge 10\%$ cross-partition transactions (\%) & Percentage of groups for which at least 10\% of incident transactions cross partition boundaries & $\dfrac{\text{groups meeting the 10\% threshold}}{9\text{ groups}} \times 100\%$ \\
\addlinespace
Average cross-partition transactions per group (\%) & Average group-level percentage of incident transactions crossing partition boundaries & Mean across 9 groups of \newline $\left(\dfrac{\text{cross-partition incident transactions}}{\text{all incident transactions}} \times 100\%\right)$ \\
\addlinespace
Domestic transactions (\%) & Percentage of transactions where seller and buyer are in the same country & $\dfrac{\text{domestic transactions}}{\text{all realised transactions}} \times 100\%$ \\
\addlinespace
Same-industry transactions (\%) & Percentage of transactions where seller and buyer are in the same industry & $\dfrac{\text{same-industry transactions}}{\text{all realised transactions}} \times 100\%$ \\
\addlinespace
Previous-supplier retention (\%) & Percentage of eligible previous-supplier relationships for which the previous supplier is selected again & $\dfrac{\text{retained eligible relationships}}{\text{all eligible previous-supplier relationships}} \times 100\%$ \\
\addlinespace
Previous-supplier eligibility (\%) & Percentage of realised transactions for which the buyer's previous supplier for the demanded industry is eligible & $\dfrac{\text{eligible previous-supplier relationships}}{\text{all realised transactions}} \times 100\%$ \\
\addlinespace
Supplier-relation turnover (\%) & Percentage of realised transactions whose supplier differs from the buyer's previous supplier for the demanded industry & $\left(1 - \dfrac{\text{retained eligible relationships}}{\text{all realised transactions}}\right) \times 100\%$ \\
\addlinespace
Active dependency edges (\%) & Percentage of possible directed group-level dependency edges that are active & $\dfrac{\text{active directed group-level edges}}{81\text{ possible directed edges}} \times 100\%$ \\
\addlinespace
Edges retained from the previous timestep (\%) & Percentage of active edges that were also active in the preceding timestep & $\dfrac{\text{edges active in both timesteps}}{\text{edges active in current timestep}} \times 100\%$ \\
\bottomrule
\end{tabularx}
\caption{Main indicators and scenario checks used in the controlled prototype.}
\label{tab:prototype_indicators}
\end{table}
\newpage
% =========================================================================
% DECLARATIONS & AVAILABILITY
% =========================================================================
\section*{Data and code availability}
All simulation scripts, configuration files, and generated summary tables and figures for both the controlled goods-market prototype and the INET Oxford macromodel assessment are publicly available on GitHub at \url{https://github.com/christen-group/abm-partitioning-graf-2026} and permanently archived on Zenodo under DOI \url{https://doi.org/10.5281/zenodo.25292488}, which always resolves to the latest release. The supplier-relation turnover analysis (Table~\ref{tab:turnover}) was added in release v1.1.0 and is reproduced by \texttt{python -m controlled.supplier\_turnover}, which re-runs the controlled scenarios with the published seeds and writes \texttt{controlled/output/tables/supplier\_turnover\_summary.csv}.
\section*{Acknowledgments}
This article is based on Claudia Graf's bachelor's thesis, ``Partitionability of Agent-Based Economic Models: A Structural Analysis of Dynamic and Stochastic Interaction Patterns''~\citep{Graf2026Thesis}, completed at the University of Applied Sciences and Arts Northwestern Switzerland (FHNW) under the supervision of Patrik Christen. This study was funded by the Institute for Information Systems at FHNW; the funder played no role in study design, data collection, analysis and interpretation of data, or the writing of this manuscript. During the underlying thesis work, OpenAI ChatGPT was used as an assistive tool to generate and revise parts of the simulation code for the controlled prototype and the INET Oxford macromodel assessment based on author specifications, as well as to brainstorm figure and table designs, clarify concepts, and iteratively edit and refine text; all generated code and text were tested, verified, and adapted by the authors. During the revision of this manuscript, Google Gemini was additionally used for structural editing, LaTeX formatting, and language polishing. For version~2 of this preprint, Anthropic Claude was used to write the supplier-relation turnover script (\texttt{controlled/supplier\_turnover.py}), to draft the corresponding results, methods and table text, and to clean the bibliography; the script was verified by reproducing the previously published supplier-retention values exactly. The authors reviewed and edited all content and take full responsibility for the publication.
\section*{Author contributions}
C.G. conceptualised, designed, and conducted the study, interpreted results, and wrote the paper. P.C. contributed to the conceptualisation of the study, supervised the study, interpreted results, edited the paper, and acquired funding for the study. All authors have read and approved this manuscript.
\section*{Competing interests}
All authors declare no financial or non-financial competing interests.
% =========================================================================
% REFERENCES
% =========================================================================
\bibliographystyle{plainnat}
\bibliography{bibliography}
\end{document}